\documentclass[preprint,12pt]{elsarticle}
\usepackage{amsmath,amssymb}
\usepackage{graphicx}
\usepackage{booktabs}
\usepackage{xurl}
\usepackage[colorlinks=true,linkcolor=blue,citecolor=blue,urlcolor=blue]{hyperref}

\journal{Physica A}

\begin{document}

\begin{frontmatter}

\title{Crowd accumulation turns bottleneck egress into a social dilemma}

\author[conicet,cab]{Sebasti\'an Bouzat}
\ead{bouzat@cab.cnea.gov.ar}
\author[conicet,cab,ib]{Marcelo N. Kuperman}
\ead{kuperman@cab.cnea.gov.ar}

\address[conicet]{Consejo Nacional de Investigaciones Cient\'{\i}ficas y T\'ecnicas (CONICET), CCT Patagonia Norte, 8400 Bariloche, Argentina}
\address[cab]{Gerencia de F\'{\i}sica, Centro At\'omico Bariloche (CNEA), 8400 Bariloche, Argentina}
\address[ib]{Instituto Balseiro, Bustillo 9500, 8400 Bariloche, Argentina}

\begin{abstract}
We study a simple model of a crowd that leaves a room through a narrow door, based on the social force model with body compression and sliding friction, in which each pedestrian either pushes or does not. We define pushing as a larger driving force with the same free walking speed for everybody, and we measure the payoffs of both strategies directly in the dynamics. Pushers spend less time in the room than non-pushers in every condition we explored, so the individual incentive to push keeps its sign, while the effect of pushing on the flow, and therefore on the other pedestrians, changes from positive to negative when the number of pedestrians in the room exceeds a threshold, about 69 for a room of 10~m and a door of 1~m. Above this threshold the four limiting payoffs have the ordering of a prisoner's dilemma, and the fraction of pushers that maximizes the flow drops from one to zero as the crowd grows. The structure of the dilemma then depends on the physical state of the crowd, and in evacuations of a fixed crowd it appears at larger crowds, a shift that a quasi-static argument based on the steady-state flow accounts for.
\end{abstract}

\begin{keyword}
Pedestrian dynamics \sep Evacuation \sep Social force model \sep Faster-is-slower effect \sep Social dilemma \sep Game theory
\end{keyword}

\end{frontmatter}

\section{Introduction}\label{sec:intro}

The motion of a dense crowd through a narrow passage can have tragic consequences. In 1968, 71 people died in a crush at Gate 12 of the River Plate stadium in Buenos Aires, as spectators were leaving the stadium after a football match \cite{MuseoHistoricoNacional_Gate12}, and in 2010, 21 people died in the crowd at the entrance of the Love Parade festival in Duisburg \cite{Helbing2012LoveParade}. Helbing, Farkas and Vicsek showed with a social force model that a crowd that tries to move faster can take longer to leave a room, since the pressure at the door favors the formation of clogs \cite{Helbing2000}. Experiments with granular materials, sheep and pedestrians have since observed this faster-is-slower effect \cite{Zuriguel2014,Garcimartin2015,Pastor2015,Garcimartin2016}.

Several works have studied pedestrian motion and evacuation using game theory \cite{Hao2011,Heliovaara2013,Bouzat2014,vonSchantz2015}. In lattice-gas and cellular-automaton models, strategies typically affect how pedestrians resolve their conflicts or modify the parameters that govern their motion \cite{Hao2011,Bouzat2014,vonSchantz2015}. These works prescribe the payoffs through assumptions about the advantage of advancing and the cost of competing for space. Heli\"ovaara et al.\ \cite{Heliovaara2013} introduced an important qualification with a spatial game between patient and impatient pedestrians. They showed that the game can be either a prisoner's dilemma or a hawk--dove game, depending on the relative magnitude of the cost of conflict and the benefit of not being overtaken. Since these quantities depend on the pedestrian's position and on external conditions, the type of game can vary across the crowd.

The present work addresses a related but different question. Rather than prescribing the payoff structure, we derive the individual incentives and the collective cost from the dynamics of a force-based model that includes body compression and sliding friction. This allows us to investigate whether the physical interactions within a crowd can change the collective consequences of a strategy as the crowd grows, even when its individual advantage remains unchanged.

For this purpose we use a very simple extension of the social force model of Ref.~\cite{Helbing2000}, in which each pedestrian is a pusher or a non-pusher. In a previous work with the same model we studied mixed populations of competitive and cooperative pedestrians, and we found that a few cooperative agents, whose behavior their neighbors imitate, reduce the evacuation time and the density near the exit \cite{Zablotsky2024Evac}. Here we focus instead on the incentives of each behavior and on how its collective effect depends on the size of the crowd. It is not our intention to provide a realistic description of evacuations, since our pedestrians differ only in the force they exert and they do not change their behavior. We find that the incentive to push has the same sign in every condition, since pushers always leave before non-pushers. The effect of pushing on the flow, on the contrary, changes sign with the number of pedestrians in the room. Below a threshold, pushing raises the flow, and a crowd in which everybody pushes leaves faster than one in which nobody pushes. Above it, pushing lowers the flow and the incentives take the form of a prisoner's dilemma. In other words, competition passes from a positive to a negative externality while the individual incentive stays the same, so the structure of the dilemma depends on the physical state of the crowd, and not only on the preferences of individuals.

We organize the article as follows. In Section~\ref{sec:model} we describe the model, the protocols, and our definitions of payoffs and of the dilemma. In Section~\ref{sec:results} we present the results, and in Section~\ref{sec:mechanism} we explain the mechanism behind them. In Section~\ref{sec:discussion} we discuss the scope of the results and possible experimental tests, and in Section~\ref{sec:conclusions} we summarize our findings.

\section{Model and protocols}\label{sec:model}

\subsection{Social force model}

We use the model of Ref.~\cite{Helbing2000}. Pedestrian $i$, with mass $m$ and velocity $\mathbf{v}_i$, obeys
\begin{equation}
m \frac{d\mathbf{v}_i}{dt} = m \frac{v_i^0\,\mathbf{e}_i - \mathbf{v}_i}{\tau_i} + \sum_{j\neq i} \mathbf{f}_{ij} + \sum_{W} \mathbf{f}_{iW}, \label{eq:sfm}
\end{equation}
where $v_i^0$ is the desired speed, $\mathbf{e}_i$ the desired direction and $\tau_i$ a relaxation time. The interaction with pedestrian $j$ is
\begin{align}
\mathbf{f}_{ij} ={}& \left\{ A\, e^{(r_{ij}-d_{ij})/B} + k\, g(r_{ij}-d_{ij}) \right\} \mathbf{n}_{ij} \nonumber\\
&+ \kappa\, g(r_{ij}-d_{ij})\, \Delta v_{ji}^{t}\, \mathbf{t}_{ij}, \label{eq:force}
\end{align}
where $d_{ij}$ is the distance between centers, $r_{ij}$ the sum of radii, $\mathbf{n}_{ij}$ and $\mathbf{t}_{ij}$ the normal and tangential unit vectors, $\Delta v^t_{ji}$ the tangential velocity difference, and $g(z)=z$ for $z>0$ and zero otherwise. The interaction with walls has the same form. We use the parameters of Ref.~\cite{Helbing2000}, $m=80$~kg, $A=2000$~N, $B=0.08$~m, $k=1.2\times10^5$~kg\,s$^{-2}$ and $\kappa=2.4\times10^5$~kg\,m$^{-1}$s$^{-1}$, with radii uniformly distributed in $[0.25,0.35]$~m. We cut the interactions beyond 1.2~m, where the social force is about 1~N, negligible compared with driving forces of hundreds of newtons. The desired direction points to the closest point of the door, shifted inwards by the radius of the pedestrian.

We integrate Eq.~(\ref{eq:sfm}) with a semi-implicit Euler scheme with time step $\Delta t=2$~ms, and we impose an explicit upper bound on the speed. The simulation proceeds in the following way. At each step we update the velocity with Eq.~(\ref{eq:sfm}), we then apply
\begin{equation}
\mathbf{v}_i \;\rightarrow\; \mathbf{v}_i\,\min\!\left(1,\frac{v_{\max}}{|\mathbf{v}_i|}\right), \label{eq:cap}
\end{equation}
and finally we update the position with the bounded velocity. Equation~(\ref{eq:cap}) belongs to the model. It limits the displacement of a pedestrian and leaves unchanged the forces of Eq.~(\ref{eq:sfm}), in particular the driving force. Halving the time step to 1~ms changes the flows by at most 0.05 pedestrians per second (ped/s) and the ratio $t_H/t_D$ defined below by at most 0.03, comparable to the statistical errors.

\subsection{Pushers and non-pushers}

In the original model a single parameter, $v_i^0$, sets both the free walking speed and the force that a pedestrian exerts when blocked, so a pedestrian with a large $v_i^0$ walks faster and pushes harder at the same time. Since we want to study pushing, we separate the two effects. We use $v_{\max}=1.5$~m/s and $\tau_i=\tau=0.5$~s for everybody, and we assign $v_H^0=3$~m/s to pushers and $v_D^0=1.5$~m/s to non-pushers. In free space both types reach the same speed $v_{\max}$, although pushers reach it sooner. For a blocked pedestrian ($\mathbf{v}_i\simeq 0$) the driving force is $m v_i^0/\tau$, which gives 480~N for pushers and 240~N for non-pushers. We call this the main definition. We refer to pushers and non-pushers with the subscripts $H$ and $D$, after the hawks and doves of evolutionary game theory \cite{MaynardSmith1982}, and we call $x$ the fraction of pushers in the crowd.

To check that our conclusions do not depend on the speed bound, we also use an alternative definition. Both types have the same desired speed, $v_H^0=v_D^0=v_{\max}=1.5$~m/s, and pushers have a shorter relaxation time, $\tau_H=0.25$~s, while non-pushers keep $\tau_D=0.5$~s. The driving forces of blocked pedestrians are again 480~N and 240~N. It is worth mentioning that both definitions describe pushing only as a larger forward force. Real pushing may also involve changes of direction, the use of arms and shoulders, and a different response to obstacles, which the model does not include.

\subsection{Protocols}

In the steady-state protocol we consider a square room of side $L=10$~m with a door of width $w=1$~m centered in one wall. The number $N$ of pedestrians in the room is constant, since we reinject each pedestrian that leaves at a random free position within 2~m of the back wall, with the same strategy. After a transient of 20~s, we measure for 180~s the flow $Q$ through the door and the flows $Q_H$ and $Q_D$ of each type. We explore $N$ from 20 to 200 and $x$ from 0 to 1 in steps of 0.1, with 5 independent realizations for each point. Near the threshold we add realizations of the pure crowds ($x=0$ and $x=1$), up to 15 or 20 for each point with $50\leq N\leq100$.

In the finite-evacuation protocol we place $N_0$ pedestrians at random positions in the room at $t=0$, and we reinject nobody. To vary only the number of pedestrians, we use a single room of side $L=15$~m for every $N_0$, from 30 to 300, with a door of 1~m. The initial density $N_0/L^2$ then grows with $N_0$, from 0.13 to 1.33~m$^{-2}$. We measure the total evacuation time and the mean exit time, with 5 realizations for each $N_0$ and each $x\in\{0,0.2,0.4,0.6,0.8,1\}$. For the quasi-static estimate of Section~\ref{sec:finite} we also measure the steady-state flow of pure crowds in the room of side 15~m. In both protocols we place the pedestrians at random positions without overlaps and at rest, and a pedestrian leaves the room when its center is 0.6~m beyond the wall of the door.

\subsection{Payoffs and dilemma}\label{sec:payoffs}

In the steady state the number of pedestrians of each type in the room does not change, and Little's law \cite{Little1961} gives the mean time that each type spends in the room per trip,
\begin{equation}
t_H(x,N)=\frac{xN}{Q_H}, \qquad t_D(x,N)=\frac{(1-x)N}{Q_D}. \label{eq:little}
\end{equation}
This estimate avoids the bias of averaging only over trips that start and end within a finite window. Equation~(\ref{eq:little}) holds only in the steady state, and in finite evacuations we measure the exit times directly.

We define the payoff of a strategy as minus its mean time per trip, $u_s(x,N)=-t_s(x,N)$ with $s\in\{H,D\}$, and the collective cost as the mean time per trip over all trips,
\begin{equation}
C(x,N)=\frac{Q_H t_H+Q_D t_D}{Q}=\frac{N}{Q(x,N)}, \label{eq:cost}
\end{equation}
where the second equality follows from Eq.~(\ref{eq:little}). At fixed $N$, minimizing the collective cost is then the same as maximizing the flow.

The model is a population game, in which the payoffs depend on the composition $x$ and on $N$ and not on the identity of the opponents. Following the usual definition of an $n$-person prisoner's dilemma \cite{Schelling1978,Dawes1980}, we say that the crowd faces a prisoner's dilemma at a given $N$ if two conditions hold. The first one is that pushing is dominant, $u_H(x,N)>u_D(x,N)$ for every composition $0<x<1$. The second one is that the equilibrium is deficient, $C(1,N)>C(0,N)$, i.e. everybody spends more time in the room when everybody pushes than when nobody does. To connect with the notation of two-player games, we also report four limiting payoffs. These are the temptation $T=-t_H(x\to0)$ of a pusher among non-pushers, the reward $R=-C(0,N)$ when nobody pushes, the punishment $P=-C(1,N)$ when everybody pushes, and the sucker's payoff $S=-t_D(x\to1)$ of a non-pusher among pushers. We estimate the limits $x\to0$ and $x\to1$ with $x=0.1$ and $x=0.9$. These values are estimates of the limiting payoffs for a finite crowd, which differ from the payoff of a single individual in an infinite population, and for small crowds they rest on very few individuals (two pushers at $x=0.1$ and two non-pushers at $x=0.9$ for $N=20$). The two conditions do not imply a strict ordering of the four limiting payoffs, since dominance for $0<x<1$ allows the difference $u_H-u_D$ to vanish at the extremes, so we verify the ordering $T>R>P>S$ directly in the simulations.

The state $x=0$ in the second condition is a cooperative reference, and it does not need to be the collective optimum. We then distinguish three compositions, the individual equilibrium $x_{\rm eq}$, the cooperative reference $x=0$, and the collective optimum $x_{\rm opt}$, which minimizes the cost $C$ and may be a mixture. The definition of the dilemma compares the first two. To compare the first and the third we use the price of anarchy \cite{Koutsoupias1999,Roughgarden2002}, which we define as a ratio of costs, $\mathrm{PoA}(N)=C(x_{\rm eq},N)/C(x_{\rm opt},N)$. By Eq.~(\ref{eq:cost}), this ratio is equal to $Q(x_{\rm opt},N)/Q(x_{\rm eq},N)$.

\subsection{Statistical analysis}

We report means and standard errors over realizations. We determine $x_{\rm opt}$ as the composition with the largest mean flow on the grid $x\in\{0,0.1,\dots,1\}$, so its resolution is 0.1. To estimate its uncertainty, in each of 500 bootstrap samples we draw five realization indices with replacement, average the flow over these realizations at every composition, and record the composition with the largest flow. We report the 10th and 90th percentiles of this distribution. We define the threshold $N_c$ as the value of $N$ at which $Q(1,N)-Q(0,N)$ changes sign, and we obtain it by linear interpolation between the sampled values of $N$. For its uncertainty we resample with replacement the realizations of each pair $(N,x)$ independently, in 2000 samples, and we report the 5th and 95th percentiles (a 90\% confidence interval). We assess the ordering of the four limiting payoffs in the same way, with 4000 bootstrap samples in which we resample the realizations of each estimate independently, and we report the fraction of samples in which each inequality holds.

\section{Results}\label{sec:results}

\subsection{Pushing always pays}

\begin{figure*}[t]
\centering
\includegraphics[width=\textwidth]{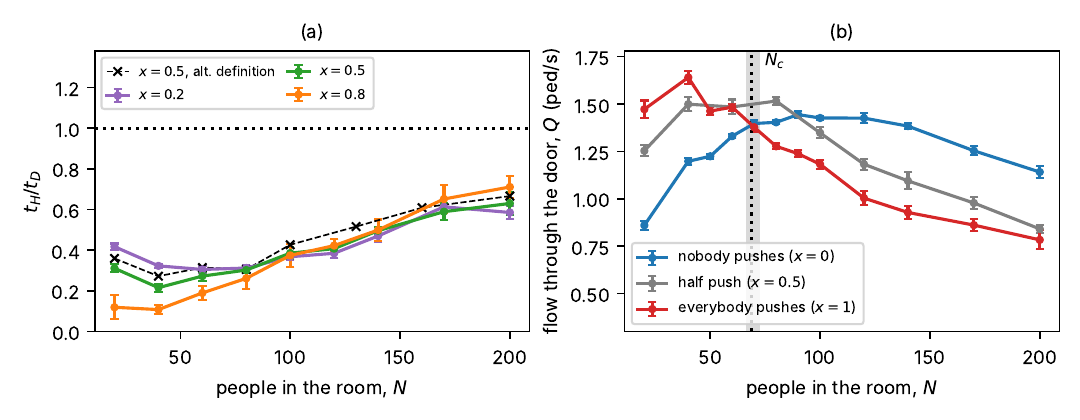}
\caption{(a) Ratio between the mean times per trip of pushers and non-pushers for three compositions with the main definition, and for $x=0.5$ with the alternative definition of pushing (crosses). (b) Flow through the door as a function of the number of pedestrians in the room, for crowds in which nobody, half or everybody pushes. The dotted line and the shaded band mark the threshold $N_c$ and its 90\% confidence interval. Error bars are standard errors.}
\label{fig:flow}
\end{figure*}

Figure~\ref{fig:flow}(a) shows the ratio $t_H/t_D$ for three compositions. As we can see, the ratio is below one in every condition we explored, with values from 0.08 to 0.75, so a pusher leaves the room before a non-pusher whatever the density and the composition. The first condition of Section~\ref{sec:payoffs} then holds at every $N$. The same happens with the alternative definition of pushing (ratios between 0.27 and 0.67 at $x=0.5$), in the parameter variants of Section~\ref{sec:robustness}, and in the finite evacuations, where pushers leave on average after 0.49 to 0.80 times the time of non-pushers. This is due to the fact that a larger driving force more often wins the competition for the gaps in the crowd and for the space near the door (Section~\ref{sec:mechanism}). The advantage decreases with density, since in a dense crowd pushers also get stuck, but it never disappears, even in crowds of 500 pedestrians (Section~\ref{sec:robustness}). The only equilibrium of the individual choice is therefore $x_{\rm eq}=1$.

\subsection{A size threshold}

We show in Fig.~\ref{fig:flow}(b) the flow as a function of $N$ for three compositions. A crowd of non-pushers reaches a flow of about 1.4~ped/s at $N\simeq100$ and keeps it, with a slow decrease at higher densities. A crowd of pushers reaches a larger maximum, 1.65~ped/s at $N\simeq40$, and its flow then decreases steadily, down to 0.8~ped/s at $N=200$. The two curves cross at $N_c=69$, with a 90\% confidence interval from 67 to 72. We interpret this behavior as the competition between two effects of the driving force (Section~\ref{sec:mechanism}), a tighter packing at the door, which raises the flow, and a pressure that favors clogs, which lowers it and needs a crowd accumulated at the door.

Table~\ref{tab:pd} lists the mean times per trip that define the four limiting payoffs. Pushing is dominant for every $N$ ($t_T<t_R$ and $t_P<t_S$). Below $N_c$ a crowd in which everybody pushes also does better than one in which nobody pushes ($t_P<t_R$), and the ordering is $T>P>R>S$. Pushing is then dominant and also collectively better than not pushing, so there is no dilemma, and the equilibrium involves no loss with respect to the cooperative reference, although it may differ from the collective optimum (Section~\ref{sec:optimum}). Above $N_c$ the ordering is $t_T<t_R<t_P<t_S$, i.e. $T>R>P>S$, and both conditions of Section~\ref{sec:payoffs} hold. The bootstrap resolves the three inequalities that define the ordering for every $N$, with a probability of at least 0.98. It is worth mentioning that $t_S$ has the largest uncertainty, since it rests on 2 to 20 non-pushers, but it is much larger than the other three times.

\begin{table*}[t]
\centering
\caption{Mean time per trip (s), with standard errors over 5 realizations, that defines the four limiting payoffs $T=-t_T$, $R=-t_R$, $P=-t_P$ and $S=-t_S$, with $t_T=t_H(0.1)$, $t_R=C(0)$, $t_P=C(1)$ and $t_S=t_D(0.9)$. The last column gives the ordering of the payoffs.}
\label{tab:pd}
\begin{tabular}{rllllc}
\toprule
$N$ & \multicolumn{1}{c}{$t_T$} & \multicolumn{1}{c}{$t_R$} & \multicolumn{1}{c}{$t_P$} & \multicolumn{1}{c}{$t_S$} & ordering \\
\midrule
20  & $9.5\pm0.3$   & $23.3\pm0.6$  & $13.6\pm0.4$   & $122\pm26$  & $T>P>R>S$ \\
40  & $13.1\pm0.4$  & $33.4\pm0.5$  & $24.4\pm0.5$   & $365\pm98$  & $T>P>R>S$ \\
60  & $17.5\pm0.4$  & $44.3\pm0.6$  & $39.9\pm1.2$   & $195\pm22$  & $T>P>R>S$ \\
80  & $23.2\pm1.3$  & $57.4\pm0.8$  & $61.6\pm1.4$   & $339\pm100$ & $T>R>P>S$ \\
100 & $29.2\pm0.9$  & $70.7\pm0.5$  & $85.4\pm2.7$   & $193\pm28$  & $T>R>P>S$ \\
120 & $38.7\pm1.9$  & $84.3\pm1.6$  & $120.2\pm4.4$  & $283\pm32$  & $T>R>P>S$ \\
140 & $64.2\pm3.7$  & $101.3\pm1.1$ & $151.7\pm5.4$  & $303\pm42$  & $T>R>P>S$ \\
170 & $100.2\pm2.2$ & $135.9\pm2.7$ & $198.6\pm7.4$  & $279\pm27$  & $T>R>P>S$ \\
200 & $120.2\pm5.6$ & $175.8\pm5.1$ & $259.4\pm15.9$ & $325\pm34$  & $T>R>P>S$ \\
\bottomrule
\end{tabular}
\end{table*}

\subsection{The collective optimum}\label{sec:optimum}

\begin{figure}[t]
\centering
\includegraphics[width=\columnwidth]{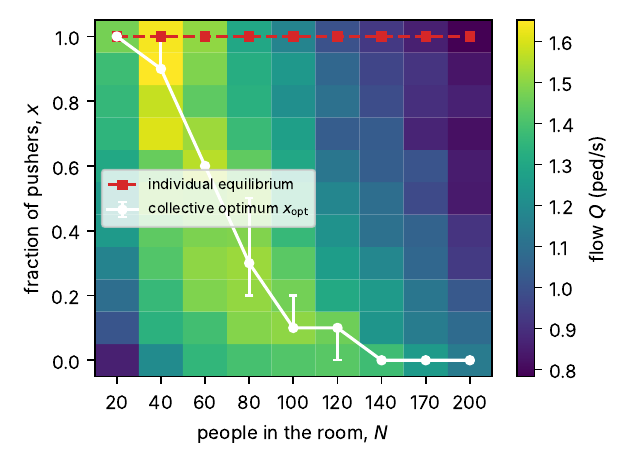}
\caption{Flow through the door as a function of the number of pedestrians $N$ and the fraction of pushers $x$. White circles: composition $x_{\rm opt}$ that maximizes the flow on the grid of step 0.1, with 10--90\% bootstrap intervals. Red squares: individual equilibrium, $x_{\rm eq}=1$ for all $N$.}
\label{fig:map}
\end{figure}

Figure~\ref{fig:map} shows the flow as a function of $N$ and $x$, together with $x_{\rm opt}$. The optimum decreases as the crowd grows. We obtain $x_{\rm opt}=1$ at $N=20$, 0.9 at $N=40$, 0.6 at $N=60$, 0.3 at $N=80$, 0.1 at $N=100$ and $N=120$, and 0 for $N\geq140$. The bootstrap intervals are narrow, except at $N=80$ (from 0.2 to 0.5), where the flow depends weakly on $x$. An interesting consequence is that between $N\simeq40$ and $N\simeq120$ the optimum is a mixture, and a crowd with some pushers has a larger flow than both pure crowds. As we show in Section~\ref{sec:mechanism}, a few pushers raise the rate at which pedestrians cross the door while they barely increase the long interruptions of the flow. The result is akin to those observed in mixtures of pedestrians or grains with different tendencies to clog, where the addition of a second species can increase the flow of the original one \cite{Nicolas2018,Madrid2021,Zablotsky2024Granular}, although in our case the two species differ only in the force they exert. The price of anarchy grows from 1 at low density to 1.17 at $N=80$ and 1.28 at $N=100$, and it takes values between 1.46 and 1.49 for $N\geq120$.

\subsection{Finite evacuations}\label{sec:finite}

\begin{figure}[t]
\centering
\includegraphics[width=\columnwidth]{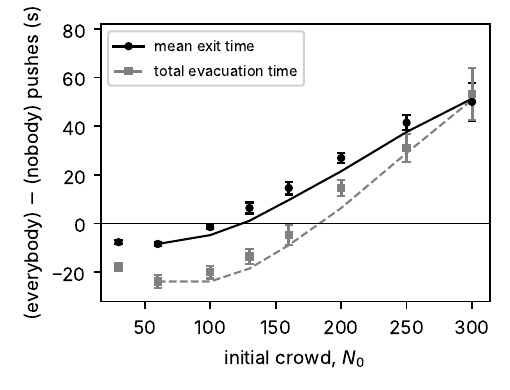}
\caption{Finite evacuations in a room of 15~m. Difference between the times obtained when everybody pushes and when nobody pushes, for the mean exit time and the total evacuation time. Points: simulations, with standard errors over 5 realizations. Lines: quasi-static estimate, Eq.~(\ref{eq:qs}).}
\label{fig:times}
\end{figure}

In practice a crowd evacuates a room that empties as it goes. We show in Fig.~\ref{fig:times} the results for a fixed room of side 15~m. For small crowds, pushing shortens both the mean exit time and the total evacuation time. The mean exit time is shorter without pushing for $N_0\geq130$ (51.6 against 58.0~s at $N_0=130$, and 128 against 178~s at $N_0=300$), and the difference changes sign at $N_0^*\simeq106$. The total evacuation time is shorter without pushing for $N_0\geq200$ (176 against 191~s at $N_0=200$), and the difference changes sign at $N_0^*\simeq170$.

These thresholds are larger than the steady-state threshold in the same room, which is about 80 (between the sampled values 60 and 100). This last value is slightly larger than in the room of 10~m, since the count $N$ includes the pedestrians that walk from the back of the room. The shift is due to the fact that the room empties during the evacuation, so the crowd goes through densities below the threshold, where pushing helps. A similar difference between protocols with reinjection and with a full discharge appears in vibrated granular silos, where the optimal composition of a mixture depends on the protocol since the height of the column decreases during the discharge \cite{Zablotsky2024Granular}. We can quantify this effect with a quasi-static argument. If the flow adapts to the instantaneous number of pedestrians, $dN/dt=-Q(N)$, the total time to evacuate $N_0$ pedestrians is $\int_0^{N_0}dN/Q(N)$. The mean exit time is $N_0^{-1}\int_0^{T}N(t)\,dt$, the time integral of the number of pedestrians still in the room, which becomes $N_0^{-1}\int_0^{N_0}N\,dN/Q(N)$. Both expressions hold up to the time needed to reach the door. The difference between everybody and nobody pushing is then
\begin{subequations}\label{eq:qs}
\begin{align}
\Delta T(N_0)&=\int_0^{N_0}\!\left[\frac{1}{Q_1(N)}-\frac{1}{Q_0(N)}\right]dN, \\
\Delta M(N_0)&=\frac{1}{N_0}\int_0^{N_0}\!N\left[\frac{1}{Q_1(N)}-\frac{1}{Q_0(N)}\right]dN,
\end{align}
\end{subequations}
where $Q_1$ and $Q_0$ are the steady-state flows for $x=1$ and $x=0$. The integrands are negative below the threshold and positive above it. The weight $N$ in $\Delta M$ gives more importance to high densities than in $\Delta T$, and this explains why the mean exit time changes sign at a smaller $N_0$ than the total time. Since the walk from the back of the room limits the steady-state flow at very low $N$, we take the contribution of the first 60 pedestrians from the simulation with $N_0=60$, and we use the steady-state flows of the room of 15~m for $60\leq N\leq300$. The lines of Fig.~\ref{fig:times} show the result. Equation~(\ref{eq:qs}) gives $N_0^*\simeq124$ for the mean exit time and $N_0^*\simeq183$ for the total time, against 106 and 170 in the simulations, and it reproduces the differences for $N_0\geq250$ within a few seconds. The quasi-static argument then accounts for most of the shift. It is a first-order description, since in an evacuation the flow depends also on the history of the crowd, such as its spatial distribution and the clogs already formed, and it overestimates both thresholds by about 15 pedestrians.

\subsection{Parameter dependence}\label{sec:robustness}

\begin{figure*}[t]
\centering
\includegraphics[width=\textwidth]{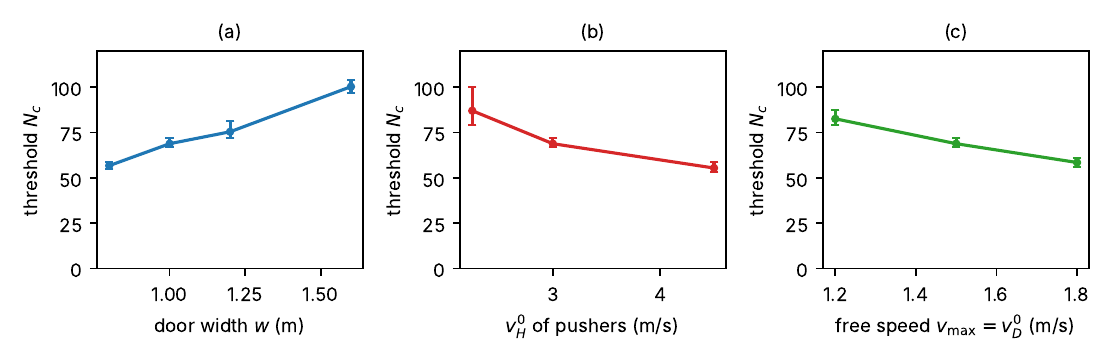}
\caption{Threshold $N_c$ as a function of (a) the door width, (b) the desired speed of pushers, which sets their pushing force, and (c) the free speed. Error bars are 90\% bootstrap confidence intervals. We compute them from 3 realizations for each point, except for the reference case ($w=1$~m, $v_H^0=3$~m/s, $v_{\max}=1.5$~m/s), for which we use 15 to 20 realizations near the threshold, and for this reason its interval is narrower.}
\label{fig:robust}
\end{figure*}

We repeated the steady-state analysis for doors of 0.8, 1.2 and 1.6~m, for pushers with $v_H^0=2.25$ and 4.5~m/s, for free speeds $v_{\max}=v_D^0$ of 1.2 and 1.8~m/s, and with the alternative definition of pushing, with 3 realizations for each point and $x\in\{0,0.5,1\}$. As we can see in Fig.~\ref{fig:robust}, a threshold exists in every case. It grows with the door width, with $N_c=57$, 69, 75 and 100 for $w=0.8$, 1.0, 1.2 and 1.6~m, which corresponds to 63 to 71 pedestrians per meter of door. It decreases with the pushing strength, with $N_c=87$, 69 and 55 for $v_H^0=2.25$, 3 and 4.5~m/s, and with the free speed, with $N_c=83$, 69 and 58 for $v_{\max}=1.2$, 1.5 and 1.8~m/s. These trends agree with the mechanism of Section~\ref{sec:mechanism}, since a wider door needs more pedestrians to build the pressure that produces clogs, while a stronger push or a faster arrival at the door builds it with fewer pedestrians. With the alternative definition we obtain $N_c=63$ (59--66). With four door widths and three realizations for each point, we take the growth of $N_c$ with $w$ as an empirical regularity of the model in this range. Our data do not determine its functional form, and a theory for the threshold remains open.

We also explored larger crowds in the room of 15~m, where the threshold is about 80 pedestrians (Section~\ref{sec:finite}), with $N=200$, 300, 400 and 500, i.e.\ mean densities up to 2.2~m$^{-2}$. For these crowds the time needed to renew all the pedestrians in the room exceeds 700~s, so we used runs of 1500~s and discarded the first 700~s, with six compositions between $x=0$ and 1 and 2 realizations for each point (3 for $x\in\{0,0.5,1\}$ and $N\geq300$). The dilemma persists for all these crowd sizes. The optimum is $x_{\rm opt}=0$, pushing lowers the flow, with $Q(1)-Q(0)=-0.52\pm0.03$, $-0.28\pm0.03$, $-0.23\pm0.02$ and $-0.15\pm0.01$~ped/s, and pushers leave before non-pushers, with $t_H/t_D=0.32\pm0.02$, $0.42\pm0.01$, $0.62\pm0.01$ and $0.75\pm0.03$ at $x=0.5$. Both the individual advantage and the collective cost decrease as the crowd grows, and the price of anarchy goes from 1.57 at $N=200$ to 1.22 at $N=500$. This seems to be due to the fact that the door is blocked a large part of the time even without pushers. At $N=500$ and $x=0$, lapses between exits longer than 1~s take a fraction $c=0.70$ of the time (Section~\ref{sec:mechanism}), so an additional force has less room to change the order of the exits and the duration of the clogs. It is worth mentioning that short runs underestimate the advantage of pushers in large crowds. In the room of 10~m with $N=200$, runs of 1000~s give the same flows of pure crowds within errors and $t_H/t_D=0.52$ at $x=0.5$, instead of 0.63 with our standard runs, so the values of Fig.~\ref{fig:flow}(a) at the largest $N$ are conservative.

\subsection{Compression exposure}

If pushers paid a cost in injuries, a mixed equilibrium could appear, as in the hawk--dove game \cite{MaynardSmith1982}. To explore this possibility we define the compression $P_i(t)=\sum_j k\,g(r_{ij}-d_{ij})$ as the sum of the elastic contact forces on $i$, including walls, and we compute per trip the dose $I_i=\int P_i\,dt$, the time with $P_i$ above 1 and 2~kN, and the largest value of $P_i$. These quantities measure mechanical exposure and not physiological damage. Pushers spend above 1~kN about twice the fraction of their time that non-pushers spend, but they spend less time in the room, so per trip the dose and the time above 2~kN are similar for both types (162 and 193~kN\,s, and 30 and 35~s, at $N=200$ and $x=0.5$). The largest compression, on the contrary, is up to 25\% larger for pushers. For a cost proportional to the dose, pushing remains dominant unless a dose of 1~kN\,s counts as much as about 800~s of delay. A cost based on the largest compression could instead reduce the advantage of pushing.

\section{Mechanism}\label{sec:mechanism}

We propose a mechanism with two different effects, and we discuss them separately. The first one rests directly on our measurements, while for the second one we rely on the statistics of the time lapses between exits.

The first effect explains the individual advantage. A pedestrian with a larger driving force more often wins the competition for a gap and for the space near the door, so pushers move ahead of non-pushers in the crowd. This happens also at low density, where the flow shows no long interruptions, and it explains why $t_H/t_D<1$ in every condition.

The second effect explains the collective outcome, and it is due to the competition of two dynamics with opposite effects on the flow. On the one hand, a larger driving force packs the pedestrians more tightly at the door and makes them cross it with less hesitation, which raises the flow. On the other hand, a larger driving force builds up pressure in the crowd behind the door, and with sliding friction this pressure favors the formation of arches that block the door for a while, akin to those observed in granular flows \cite{Zuriguel2014}, where friction increases both the probability and the stability of arches \cite{Zablotsky2024Granular}. The second effect needs a crowd accumulated at the door, so it grows with $N$. To test this picture we measured the time lapses between consecutive exits in the steady state, a quantity commonly used to characterize clogs in silos \cite{Madrid2021}. We call $c$ the fraction of time spent in lapses longer than 1~s, and $r=Q/(1-c)$ the rate of exits while the door flows, so that $Q=r(1-c)$. Table~\ref{tab:lapses} shows both factors for pure and mixed crowds. At $N=100$ and $N=160$ pushing raises $r$, which is the first dynamics, and it also raises $c$, which is the second one. At $N=100$, a quarter of pushers raises $r$ from 1.82 to 2.09~ped/s while $c$ grows only from 0.23 to 0.28, and the flow grows. For larger fractions $r$ saturates while $c$ keeps growing, and the flow decreases, which is the origin of the mixed optimum of Section~\ref{sec:optimum}. At $N=160$, $c$ grows faster than $r$ for any fraction of pushers, and the flow decreases monotonically with $x$. At $N=40$, on the contrary, pushing reduces $c$. At this density the long lapses occur with pedestrians at the door but without physical contact, since the social repulsion between them and with the door frame balances the driving force of non-pushers, and pushers overcome it. Within this interpretation, $N_c$ is the number of pedestrians at which the growth of $c$ starts to dominate, so that $\partial Q/\partial x<0$ for pure crowds. We did not identify arches geometrically, so some long interruptions could come from other collective rearrangements near the door.

We also asked whether the collective cost comes from local interactions between pushers at the door or from the state of the whole crowd. For this purpose we recorded the positions of all the pedestrians every 0.4~s in the steady state, for $N=40$, 100 and 160 and $x\in\{0,0.25,0.5,0.75,1\}$, with 3 realizations of 250~s. In mixed crowds pushers occupy the region near the door and non-pushers accumulate at the periphery of the crowd, but this stratification accounts for all the spatial structure. Once we keep the distance and the angle of each pedestrian with respect to the door, the fraction of neighbors of the same type (within 0.75~m) exceeds that of a random reassignment of the types by at most 0.005. We then computed the probability that the door is blocked, i.e.\ that the instant falls in a lapse between exits longer than 1~s, as a function of the composition of the pedestrians within 1~m of the door. At $N=160$ and $x=0.5$ this probability is 0.60 when only non-pushers stand at the door and 0.65 when only pushers do, while for the whole crowd it grows from 0.43 for $x=0$ to 0.68 for $x=1$. When only non-pushers stand at the door, the probability is 0.63 if at least two thirds of the pedestrians between 1 and 3~m from the door are pushers, and 0.47 if less than one third are. The clogs then depend on the pressure that the crowd behind transmits to the door, and not on who occupies it. This supports the description of the problem as an $n$-person game, in which every pusher adds to a pressure that all the pedestrians share, rather than as a sum of pairwise games between neighbors, as in the spatial game of Ref.~\cite{Heliovaara2013}.

\begin{table}[t]
\caption{Decomposition of the flow, $Q=r(1-c)$, in the steady state, where $c$ is the fraction of time spent in lapses between exits longer than 1~s and $r$ is the rate of exits while the door flows. Means and standard errors over 3 realizations of 180~s.}
\label{tab:lapses}
\begin{tabular}{rclll}
\toprule
$N$ & $x$ & \multicolumn{1}{c}{$Q$ (ped/s)} & \multicolumn{1}{c}{$r$ (ped/s)} & \multicolumn{1}{c}{$c$} \\
\midrule
40  & 0    & $1.21\pm0.02$ & $1.79\pm0.01$ & $0.32\pm0.01$ \\
40  & 0.25 & $1.40\pm0.03$ & $1.73\pm0.02$ & $0.19\pm0.02$ \\
40  & 0.5  & $1.51\pm0.03$ & $1.80\pm0.02$ & $0.17\pm0.01$ \\
40  & 1    & $1.67\pm0.05$ & $2.05\pm0.01$ & $0.18\pm0.03$ \\
\midrule
100 & 0    & $1.41\pm0.01$ & $1.82\pm0.01$ & $0.23\pm0.01$ \\
100 & 0.25 & $1.50\pm0.04$ & $2.09\pm0.03$ & $0.28\pm0.01$ \\
100 & 0.5  & $1.34\pm0.05$ & $2.28\pm0.05$ & $0.41\pm0.03$ \\
100 & 1    & $1.21\pm0.06$ & $2.30\pm0.03$ & $0.47\pm0.02$ \\
\midrule
160 & 0    & $1.25\pm0.01$ & $2.22\pm0.04$ & $0.44\pm0.01$ \\
160 & 0.25 & $1.07\pm0.03$ & $2.43\pm0.03$ & $0.56\pm0.01$ \\
160 & 0.5  & $1.04\pm0.04$ & $2.52\pm0.09$ & $0.59\pm0.03$ \\
160 & 1    & $0.84\pm0.05$ & $2.84\pm0.02$ & $0.71\pm0.01$ \\
\bottomrule
\end{tabular}
\end{table}

\section{Discussion}\label{sec:discussion}

Previous works already suggested that the faster-is-slower effect can turn an evacuation into a social dilemma \cite{Helbing2000,Heliovaara2013,Bouzat2014}. The main point of our results is a different one, the separation between the individual incentive and the collective effect of a strategy. In all the conditions we explored $u_H(x,N)-u_D(x,N)>0$, so pushing always pays. What changes with the number of pedestrians is the sign of $\partial Q/\partial x$, the effect of pushing on the flow and therefore on the other pedestrians, which depends on how the crowd transmits forces and on the capacity of the door. The structure of the dilemma then depends on the physical state of the system as well as on the preferences of the agents. A model in which the game is a prisoner's dilemma for every crowd size would miss both the regime where a crowd of pushers leaves faster than a crowd of non-pushers and the intermediate regime where the collective optimum is a mixture.

We have expressed the threshold as a number of pedestrians in a room of fixed size, and we need some care to translate it into a density. In the room of 10~m the threshold corresponds to a mean density of 0.69~m$^{-2}$, while in the room of 15~m the threshold, about 80 pedestrians, corresponds to 0.36~m$^{-2}$. If the mean density of the room were the relevant variable, the threshold in the larger room would be about 155 pedestrians. The relevant quantity seems to be the number of pedestrians accumulated near the door, which sets the pressure transmitted to it, and the mean density is only a convenient way of expressing it for a given geometry. A practical consequence is that measures that limit this accumulation, such as a staggered access to the door or wider exits, could keep a crowd below the threshold, where competition does not harm the flow.

The separation between incentive and externality has a non-trivial consequence for any dynamics of the strategies. Since pushing is dominant for every crowd size, an imitation or learning rule based only on individual payoffs would drive the crowd towards $x=1$ also above $N_c$, where the collective optimum is close to $x=0$. Reaching the optimum would then require some mechanism beyond individual payoffs, such as social norms, a shared identity, instructions, or a physical intervention that changes the flow, like an obstacle in front of the door \cite{Helbing2000}. In the same model, the imitation of a few trained cooperative agents reduces the evacuation time and the density near the exit \cite{Zablotsky2024Evac}, which shows that such a mechanism can be effective. Our results add that these mechanisms matter above the threshold, since for smaller crowds competition does not reduce the flow.

Our results also bear on the discussion about panic in crowds \cite{Haghani2019,Drury2009}. In the model, a collective loss of about 50\% in the time per trip arises from pedestrians who simply choose the option that gets them out sooner, provided that the crowd is dense enough. This shows that such a loss does not require irrational behavior. It does not show that this mechanism alone explains the behavior of real crowds, and the cooperation frequently observed in real emergencies \cite{Drury2009} involves social processes that the model does not include.

Besides the limitations that we discussed above (fixed strategies, pushing described only as a forward force, and mechanical exposure instead of injury), we explored square rooms with a single door, and the number of realizations limits the precision of the thresholds in the parameter variants to about 5 to 10 pedestrians.

Experiments can test the predictions of the model, and we distinguish two groups of predictions. Experiments with a controlled fraction of competitive participants at a fixed crowd size \cite{Nicolas2017,Garcimartin2016} can test two predictions directly. The first one is that competitive participants leave before cooperative ones in a mixed crowd. The second one is that the flow increases or decreases with the fraction of competitive participants, depending on whether the crowd is below or above the threshold. The other group of predictions requires new experiments that vary the size of the crowd at fixed composition. These predictions are that the composition that maximizes the flow decreases with the size of the crowd, and that the threshold grows with the door width. Our previous experiments with A.~Nicolas et al.\ \cite{Nicolas2017} provide an experimental illustration of the low-pressure regime. In those experiments, more than 80 participants repeatedly passed through a 72-cm-wide doorway under a controlled protocol with reinjection. Increasing the fraction of selfish participants, or asking participants to walk more hurriedly, increased the flow rate, which reached about 2.4 pedestrians per second in the most competitive condition. We observed no faster-is-slower effect. This result is consistent with the present findings below the threshold, where competition enhances the flow. However, a direct comparison with the threshold $N_c$ is not possible, since the experiments used a reinjection protocol and measured the local density near the exit, whereas in our model we define $N_c$ in terms of the total number of pedestrians in the room. The experimental flows also involved limited pushing, and the transient clogs at the doorway dissolved rapidly. Thus, these experiments did not probe the high-pressure regime in which the collective cost of pushing becomes dominant.

\section{Conclusions}\label{sec:conclusions}

We have analyzed a simple model of a crowd that leaves a room through a narrow door, based on the social force model with contact forces, in which pedestrians either push or do not. We measured the payoffs directly in the dynamics and found that pushing is individually dominant in every condition, with two definitions of pushing, while its effect on the flow changes sign at a threshold number of pedestrians. The individual incentive then keeps its sign while the externality passes from positive to negative. Below the threshold, a crowd in which everybody pushes leaves faster than one in which nobody pushes. Above it, the four limiting payoffs have the ordering of a prisoner's dilemma, the fraction of pushers that maximizes the flow drops to zero, and the mean time per trip grows by about 50\% when everybody pushes. The dilemma persists in crowds of up to 500 pedestrians, although both the advantage of pushers and the collective cost of pushing decrease. For a room of 10~m and a door of 1~m the threshold is about 69 pedestrians in the steady state, and it grows with the door width and decreases with the pushing strength. In a finite evacuation the dilemma appears at larger initial crowds, and a quasi-static argument based on the steady-state flow accounts for most of this shift. Pushers receive a similar compression dose per trip and a larger peak compression, so a cost proportional to the dose does not restore a mixed equilibrium, while a cost based on peaks could.

There is however a caveat: our pedestrians do not change their behavior, so the model does not tell which composition a real crowd would reach. A concrete next step would be to let the strategies evolve during the evacuation, extending the imitation of cooperative behavior of Ref.~\cite{Zablotsky2024Evac} to rules that include social information such as norms that depend on the perceived pressure, and to compare the composition that the crowd reaches with the collective optimum of Fig.~\ref{fig:map}.

\section*{Declaration of competing interest}

The authors declare that they have no known competing financial interests or personal relationships that could have appeared to influence the work reported in this paper.

\section*{Data availability}

Data will be made available on request.

\bibliographystyle{elsarticle-num}
\bibliography{bottleneck_dilemma}

\end{document}